# Phonon Monte Carlo Study of Thermal Transport between a Nanoscale Tip and a Substrate

Masoud Aghaamini[1], Liping Wang[2], Qing Hao[1]*

[1] Department of Aerospace and Mechanical Engineering, University of Arizona, Tucson, AZ 85721, U.S.A

[2] School for Engineering of Matter, Transport and Energy, Arizona State University, Tempe, AZ 85287-6106, U.S.A

*Corresponding authors: Qing Hao (qinghao@arizona.edu)

## Abstract

Heat transfer across nanocontacts is fundamentally important for the thermal management of nanostructured devices, thermal interface materials, and scanning thermal microscopy (SThM). In particular, experimentally measured heat dissipation into a substrate as a function of nanoscale heater size has been widely used to probe the phonon mean free path spectrum. In this work, frequency-dependent phonon Monte Carlo (MC) simulations are coupled with Fourier’s law analysis to bridge nano- to macroscale thermal transport to quantify the contact-size-dependent effective thermal conductivity ($k_{\mathrm{eff}}$) of Si and GaN substrates under nanoscale tip heating. The Si results are compared with recent SThM measurements based on atomic force microscopy reported by Shin *et al.* (*Int. J. Therm. Sci.* **220**, 110395 (2026)). As the contact-spot radius decreases, ballistic phonon transport from the contact region into the substrate becomes increasingly dominant, resulting in a substantial reduction in $k_{\mathrm{eff}}$ due to the associated ballistic thermal resistance. For Si, $k_{\mathrm{eff}}$ decreases from approximately 26.2 to 1.3 $\mathrm{W/(m \cdot K)}$ as the contact-spot radius decreases from 100 to 3 nm. For GaN, $k_{\mathrm{eff}}$ decreases from approximately 23.6 to 0.9 $\mathrm{W/(m \cdot K)}$ over the same range of contact-spot radii. A suppression function for isothermally heated circular contacts on a semi-infinite substrate is developed using gray-body phonon MC simulations. The fitted rational expression captures both the diffusive limit and the correct ballistic asymptotic behavior. Using this suppression function, the predicted effective thermal conductivities of Si and GaN agree with frequency-dependent phonon MC simulations, with mean absolute percentage errors of 3.25% and 2.70%, respectively.

## 1. Introduction

At macroscopic length scales, heat conduction is commonly described by Fourier’s law using a bulk thermal conductivity [1]. This description becomes inaccurate when the characteristic dimensions of the structure become comparable or even smaller than the mean free paths (MFPs) of dominant heat carriers, *i.e*., phonons in dielectrics and semiconductors. Instead of phonons propagating in a small structure, non-diffusive phonon transport can also occur for phonons passing through geometrical constrictions whose size $D$ is comparable with or shorter than the MFP $\Lambda$ of these phonons, *e.g*., nanosized heaters on a macroscale substrate [2-5]. In this situation, phonons with $\Lambda > D$ have fewer opportunities to be scattered near the constriction. In particular, phonons with $\Lambda \gg D$ travel ballistically away from the constriction location, in analogy to thermal radiation over a region with a characteristic length $\sim\Lambda$. The actual heat flux can be much lower than the predictions of Fourier’s law that assumes diffusive phonon transport. The associated ballistic thermal resistance $R_b$ has been analyzed in nanoscale constrictions and observed in localized hot spots and nanoscale heated interfaces [4, 6, 7]. The same size-dependent contact physics is also relevant to thermal interface materials, advanced electronic packaging, and nanostructure-based devices, where heat transport occurs across small or heterogeneous contact regions [8-10].

The ballistic thermal resistance associated with nanocontacts is a critical consideration in scanning thermal microscopy (SThM) based on atomic force microscopy (AFM), where both the ballistic thermal resistance at the tip–sample contact and the thermal contact resistance must be incorporated into the thermal circuit [11]. As the pursuit of higher spatial resolution drives the use of increasingly fine AFM tips, the influence of ballistic thermal resistance for reduced $D$ values becomes more pronounced. This effect can significantly impact the accuracy of temperature mapping and should therefore be carefully considered in the thermal analysis of high-resolution SThM. Similar issues are well known for the nanosized contact between a nanostructure and a substrate [7]. For instance, $R_b$ is the bottleneck for heat transfer in thermal interface materials based on carbon nanotube forests grown on a substrate [8, 9]. Here $R_b$ values on both the grown substrate and the opposite surface are orders of magnitude larger than other thermal resistances [9]. For nanowire-based electronic devices, $R_b$ also plays an important role in thermal management and must be carefully considered in the design and operation of power electronic and nanoelectronic devices [10].

For fundamental studies, the size $D$ of heating patterns on a sample has been varied in pump-probe measurements to extract the phonon MFP distributions. These measurements use a probe laser to detect the temperature variation of the sample surface that is thermally excited by a pump laser [12]. In modeling, the spectral lattice thermal conductivity $k_L(\omega, p)$ of a ballistic phonon mode is suppressed relative to its bulk value $k_{L,Bulk}(\omega, p)$ as $k_L(\omega, p)/k_{L,Bulk}(\omega, p) \sim D/$ $\Lambda_{\omega,p}$ [6], where $\omega$ and $p$ denote the phonon angular frequency and polarization, respectively, and $\Lambda_{\omega,p}$ is the corresponding phonon MFP. By varying $D$ over the range of phonon MFPs, $k_L(\omega, p)$ for different phonon modes can be determined. In experiments, the adjusted $D$ values include the thermal penetration depth by changing the modulation frequency (>200 nm for silicon (Si) and similar materials) [13-15], the laser beam diameter (15–60 μm) [16], the period of laser-induced thermal gratings on a suspended Si film (~1–10 μm) [17, 18], width of periodic Ni lines (65 nm–2 μm) [4] or Al lines (50 nm–2 μm) [19], and the size of periodic laser-heated Al nanopillars (30 nm–60 μm) [5]. The nanofabricated metallic patterns can cover a wide range of phonon MFPs, whereas other heating patterns cannot be used to probe the ballistic transport of phonons with sub-100 nm MFPs. As the most advanced method, a metal-polymer bilayer can be further coated in regions surrounding the Al pillars to prevent laser heating of the sample in these regions and minimize the contribution of these surrounding regions on the reflected probe-beam signal [5].

Instead of using heating spot sizes defined by laser-induced thermal gratings or nanofabricated metallic patterns, recent SThM experiments by Shin *et al*. demonstrated that varying the tip-sample contact diameter from 6 to 100 nm produces a contact-size-dependent effective thermal conductivity of the measured substrate and can be used to extract heat-carrier MFP distributions [20]. Based on the modified ballistic-diffusive equations, which provide a simplified approximation to the phonon Boltzmann transport equation (BTE), an approximate theoretical solution was also derived to explain the measured effective thermal conductivity, $k_{\mathrm{eff}}(r_0)$, as a function of the contact-spot radius $r_0$. In this simplified solution, the phonon distribution function is decomposed into a diffusive component arising from phonon scattering within the medium and a ballistic component associated with phonons originating from the boundaries [21, 22]. Dulhani and Lee [23] previously solved the gray-phonon BTE using a finite-volume method for a tip–substrate configuration, examining thermal resistance contributions from the probe, contact region, and substrate. However, their analysis considers only Si substrates and assumes a constant phonon MFP of 260.4 nm, limiting the applicability of their results to other substrate materials and realistic phonon MFP distributions. In this work, phonon Monte Carlo (MC) simulations are used to accurately determine the effective thermal conductivity $k_{\mathrm{eff}}(r_0)$. Two representative semiconducting materials, Si and gallium nitride (GaN), are considered in the frequency-dependent phonon MC simulations. Both materials have been extensively studied in terms of their phonon MFP distributions [5, 12, 14-16], and experimental measurements of $k_{\mathrm{eff}}(r_0)$ are also available for Si [20]. In addition, a geometry-specific suppression function, $S(\Lambda/(2r_0))$, is extracted from gray-body phonon MC simulations and represented using analytical fitting expressions. The one-parameter rational expression in Eq. (7) is constructed to recover both the diffusive limit and the correct asymptotic behavior in the ballistic regime. This fitted suppression function is subsequently combined with the bulk Si and GaN phonon MFP distributions to predict the contact-size-dependent effective thermal conductivity, which agrees well with the direct frequency-dependent phonon MC results.

## 2. Simulation methodology

### 2.1. Simulation scheme

Fig. 1 illustrates the hybrid simulation scheme for heat transport beneath the AFM tip–substrate contact, modeled as an idealized circular isothermal boundary without explicitly resolving thermal transport within the tip or an interfacial contact resistance. The remainder of the substrate surface is treated as adiabatic. To reduce the computational cost, only one-quarter of the structure is simulated, with the symmetric planes treated as specular phonon-reflection boundaries.

For both Si and GaN, the tip-sample contact is represented by a circular isothermal region of radius $r_0 = 3 - 100\ nm\ (i.e., \text{diameter}\ D = 2r_0 = 6 - 200\ nm)$ at 310 K, while the boundary of the $50\ \mu\text{m} \times 50\ \mu\text{m} \times 50\ \mu\text{m}$ Fourier domain is maintained at 300 K. The initial temperature distribution throughout the Fourier domain is obtained from COMSOL simulations based on Fourier’s law. Near the heated tip, the temperature distribution within the $2.0\ \mu\text{m} \times 2.0\ \mu\text{m} \times 2.0\ \mu\text{m}$ phonon MC domain is subsequently refined using phonon MC simulations that consider frequency-dependent phonon MFPs [24]. These simulations track the transport and scattering of individual phonon bundles to statistically solve the phonon BTE. To accelerate the simulation, a deviational MC technique is employed here [25, 26], which only tracks phonons related to the deviation of the phonon distribution function $f$ from the equilibrium $f_0$ as the Bose-Einstein distribution at a reference temperature. At the boundaries of the phonon MC domain, isothermal wall boundary conditions are imposed, with the wall temperature determined from the corresponding Fourier-law solution. Under this boundary condition, all phonons incident on the wall are absorbed, while phonon emission from the wall is governed by blackbody phonon emission at the prescribed wall temperature [27]. This hybrid treatment follows the general strategy adopted in previous multiscale phonon-transport simulations, in which the MC method is applied only to the near-transistor region, while Fourier’s law is used to describe heat transport farther from the heat source [10, 28, 29].

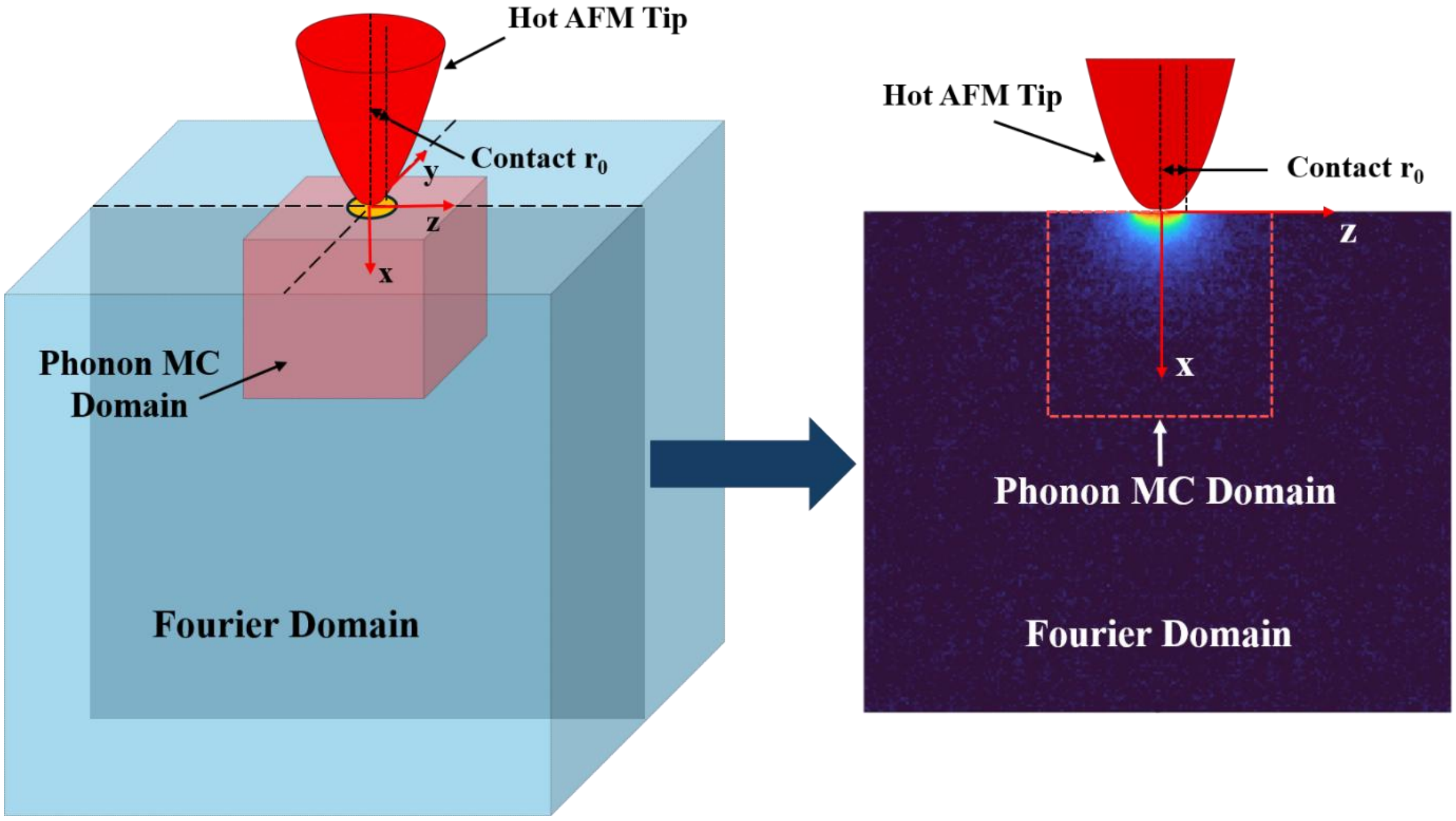

**Fig. 1.** Schematic of the hybrid simulation geometry, showing a three-dimensional view of the Fourier domain, the near-contact phonon MC domain, and the circular AFM tip contact with radius $r_0$, along with the corresponding cross-sectional view in the $x$-$z$ plane.

## 2.2. Parameters used in phonon MC simulations

Only acoustic phonons were included in the phonon MC simulations because optical phonons have substantially shorter MFPs and therefore make a negligible contribution to the lattice thermal conductivity [1]. An isotropic acoustic phonon dispersion was assumed following a sine-shaped Born–von Karman form, which has been used in prior phonon modeling and MC simulations [10, 24, 28-30],

$$\omega(k) = \omega_{\max} \sin\left(\frac{\pi k}{2k_0}\right), \qquad (1)$$

where $k$ is the phonon wave-vector magnitude, $k_0$ is the cutoff wave-vector and $\omega_{\max}$ is the maximum angular frequency. The group velocity was obtained from $v_g = d\omega/dk$. The dispersion and density-of-states tables were generated separately for Si and GaN and then used as the input to the phonon MC simulations. During the phonon movement, they can be scattered by other phonons or impurities. The overall relaxation time $\tau$ is given as [28, 30, 31],

$$\tau^{-1}(\omega, T) = A\omega^4 + B_1\omega^2 T \exp\left(-\frac{B_2}{T}\right), \qquad (2)$$

where the first term represents impurity or point-defect scattering and the second term represents Umklapp phonon-phonon scattering. The phonon model parameters used for Si and GaN are listed in Table 1. The Si parameters were adopted from previous fits to the temperature-dependent thermal conductivity of bulk Si [30, 31]. The GaN parameters were fitted to the bulk GaN thermal-conductivity data used in the present model [28, 32]. The parameters for both materials have been employed in phonon MC simulations of nanoporous Si thin films [33-35] and GaN-based power electronic devices [10, 28, 29]. The simulation results show good agreement with experimental measurements, particularly in capturing the temperature-dependent in-plane thermal conductivity of Si thin films with varying porous patterns [33-35].

Fig. 2 shows the normalized accumulated lattice thermal conductivity ($k_L$) for both materials. The accumulation function gives the cumulative contribution to lattice thermal conductivity from phonons with MFPs shorter than a specified $\Lambda$ [16, 36, 37]. Both Si and GaN show broad phonon MFP spectra ranging from nanometers to millimeters. For Si, approximately 50% of the accumulated lattice thermal conductivity is reached at $\Lambda \approx 0.53\ \mu\mathrm{m}$, and 90% is reached at $\Lambda \approx 15.44\ \mu\mathrm{m}$. The Si curve agrees reasonably with the room-temperature broadband frequency-domain thermoreflectance (BB-FDTR) measurements by Regner *et al*. at 311 K [14] and the first-principles prediction by Esfarjani *et al*. at 300 K [38]. Additional comparisons with the experimentally reconstructed accumulation reported by Zeng *et al.*[19] and molecular-dynamics and first-principles predictions are included in Fig. 2(a) [39, 40]. For GaN, the accumulation curve is shifted to longer MFPs, with approximately 50% accumulation at $\Lambda \approx 1.2\ \mu\text{m}$ and 90% accumulation at $\Lambda \approx 38\ \mu\text{m}$. The GaN curve is consistent with the BB-FDTR measurements of Freedman *et al*. at 309 K [15], previous GaN accumulation modeling [28] and the first-principles results reported by Huang *et al.* [41]. In contrast to these complex phonon MFP distributions, the simplified phonon MFP model employed here can be readily incorporated into phonon MC simulations, particularly for cases involving large temperature gradients within the material. In comparison, first-principles phonon MFPs are typically available only at a limited number of discrete temperatures, while incorporating realistic phonon dispersion relations into simulations remains computationally challenging.

**Table 1.** Phonon parameters used for Si and GaN in phonon MC simulations.

| Parameter (Unit) | Si | GaN |
| --- | --- | --- |
| $k_0$ ($10^{10}$ $\text{m}^{-1}$) | 1.14 | 1.094 |
| $\omega_{max}$ ($10^{13}$ rad/s) | 4.41 | 3.50 |
| $A$ ($10^{-45}$ $\text{s}^3$) | 1.69 | 5.26 |
| $B_1$ ($10^{-19}$ s/K) | 1.53 | 1.10 |
| $B_2$ (K) | 140 | 200 |

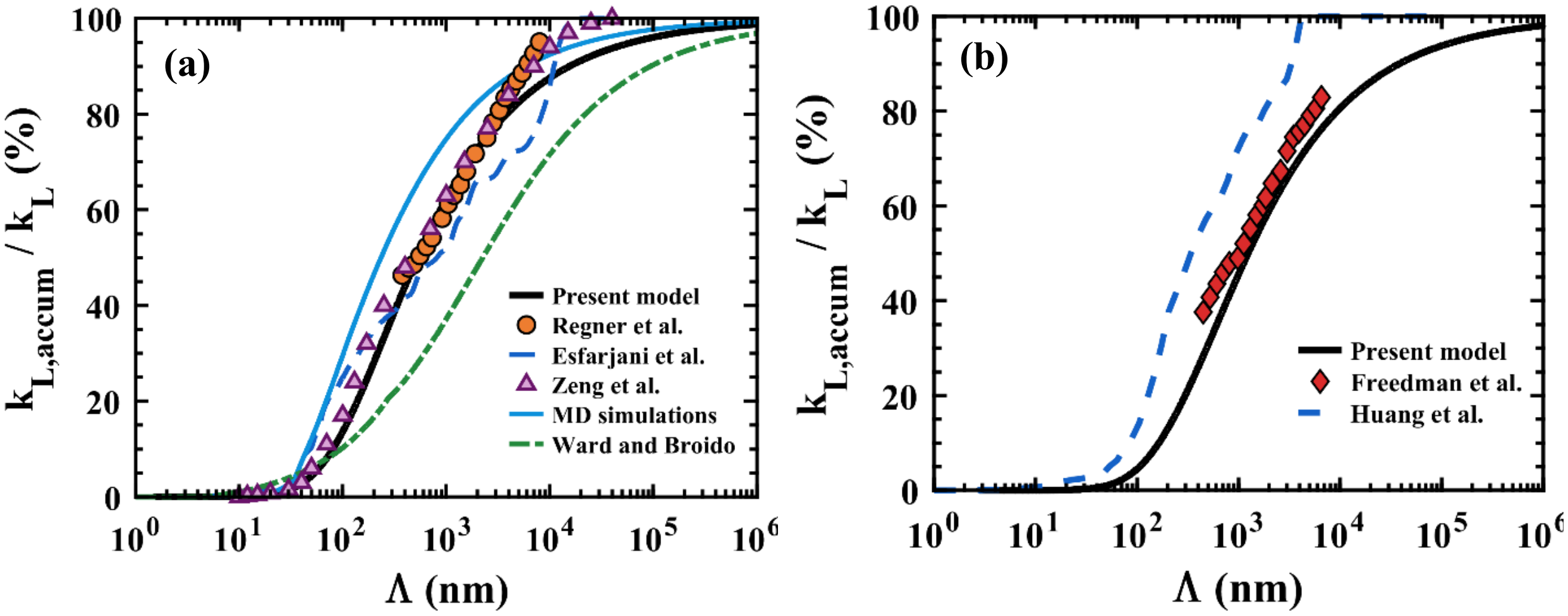

**Fig. 2.** Normalized accumulated lattice thermal conductivity for (a) Si and (b) GaN at 300 K. Black curves represent the present phonon models. The Si results are compared with Regner *et al*. [14], Esfarjani *et al.* [38], Zeng *et al.* [19], and additional molecular-dynamics [39] and Ward-Broido first-principles [40] results. The GaN results are compared with Freedman *et al.* [15] and Huang *et al.* [41].

## 2.3. Extraction of effective thermal conductivity

For each contact radius $r_0$, the phonon MC simulation monitors the net heat rate $Q$ transferred through the tip-substrate contact, calculated from the difference between emitted and absorbed phonon energy at the contact spot per unit time. The corresponding MC thermal resistance is

$$R_{\mathrm{MC}}(r_0) = \frac{T_h - T_\infty}{Q_{\mathrm{MC}}(r_0)}. \qquad (3)$$

where $T_h$ is the isothermal contact-spot temperature, $T_\infty = 300$ K as the environmental temperature, and $Q_{\mathrm{MC}}$ is the heat rate at the contact spot.

The effective thermal conductivity was then extracted by comparing $Q_{\mathrm{MC}}$ with the Fourier-law predictions ($Q_{\mathrm{F}}$) obtained from COMSOL using the corresponding bulk lattice thermal conductivities ($k_{\mathrm{ref}}$). For an isothermal circular contact of radius $r_0$ on an otherwise adiabatic surface of a semi-infinite substrate, the Maxwell heat-spreading resistance is $R_{\mathrm{sp}} = 1/4k_{\mathrm{ref}}r_0$ [42]. The corresponding Fourier heat rate is $Q_{\mathrm{F}} = 4k_{\mathrm{ref}}r_0(T_h - T_\infty)$. The contact-size-dependent effective thermal conductivity was defined as

$$k_{\mathrm{eff}}(r_0) = k_{\mathrm{ref}} \frac{Q_{\mathrm{MC}}(r_0)}{Q_{\mathrm{F}}(r_0; k_{\mathrm{ref}})}. \qquad (4)$$

## 3. Results and discussion

### 3.1. Temperature distribution beneath the tip-substrate contact

Fig. 3 shows representative steady-state temperature distributions obtained from the phonon MC simulations for Si and GaN at contact radii of 30 and 100 nm. The temperature field is shown in the x-z plane passing through the center of the circular heated contact. For both materials, the maximum temperature occurs beneath the heated contact and gradually decreases with distance into the substrate as heat transports away from the contact region. The temperature distribution is strongly affected by the contact size, with the smaller contact producing a more spatially localized thermal disturbance near the substrate surface. These temperature fields provide the local thermal response from which the heat transfer through the tip–substrate contact and the corresponding effective thermal conductivity are evaluated.

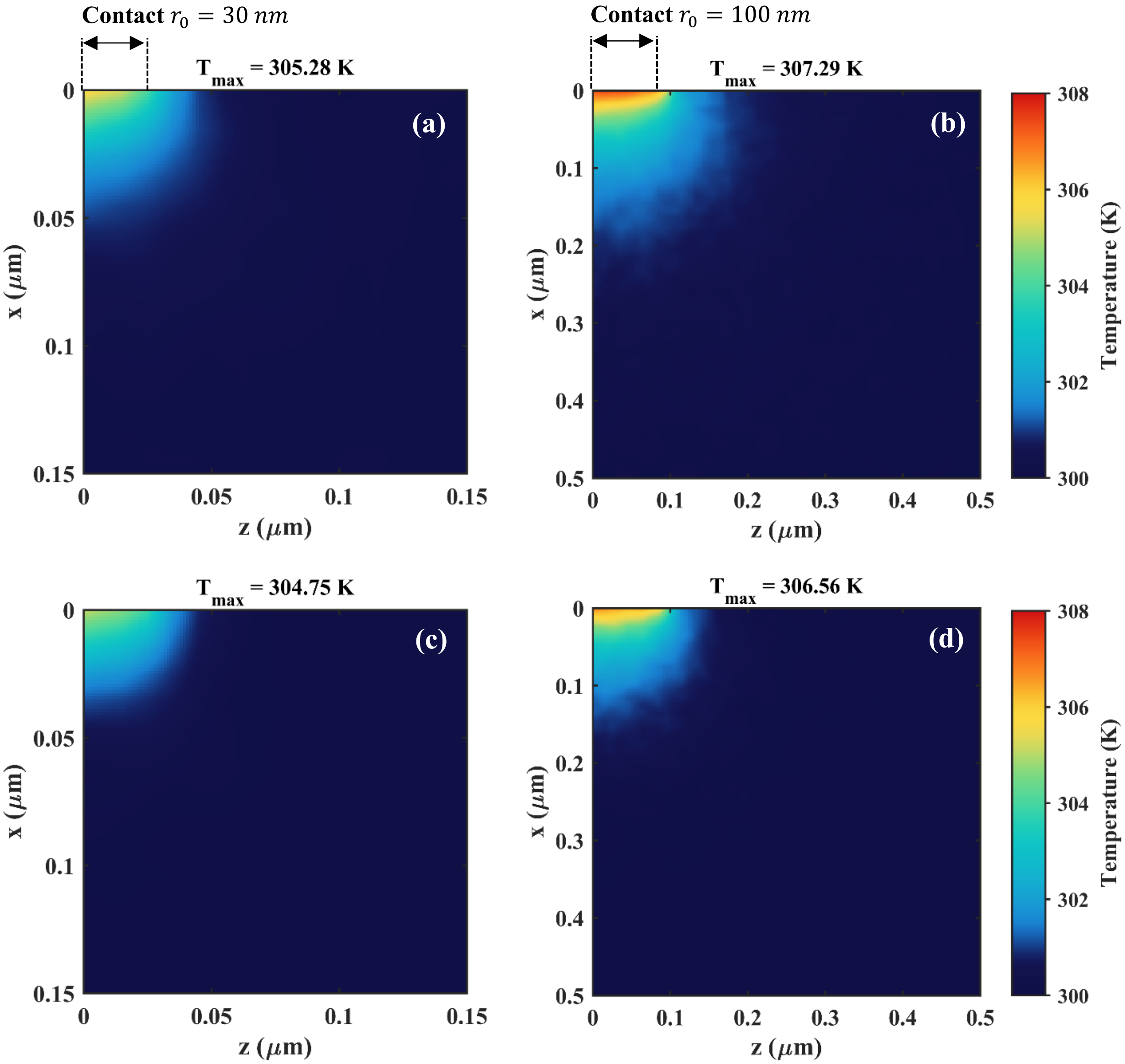

**Fig. 3.** Steady-state temperature distributions beneath the circular tip–substrate contact obtained from the phonon MC simulations: (a) Si at $r_0 = 30$ nm, (b) Si at $r_0 = 100$ nm, (c) GaN at $r_0 = 30$ nm, and (d) GaN at $r_0 = 100$ nm. The distributions are shown in the (x)-(z) plane through the center of the heated contact.

### 3.2. Suppression function

The suppression function $S$ characterizes the reduction in phonon heat transport relative to its bulk diffusive contribution. MFP-dependent suppression functions are widely employed to quantify the effects of nanoscale geometries on thermal transport. Romano and Grossman developed suppression-function-based approaches for nanoporous materials [43, 44], while Romano and Kolpak extended the framework to directional phonon suppression [45]. In this work, a dimensionless suppression function is determined for the circular heated-contact geometry. The relevant dimensionless parameter is defined as

$$\chi = \frac{\Lambda}{\mathrm{D}} = \frac{\Lambda}{(2\, r_0)}. \qquad (5)$$

where $D$ is the contact diameter. In the diffusive limit ($\Lambda \ll D$), $S$ approaches unity as the case for the Fourier’s law, whereas $S$ decreases to zero as ballistic phonon transport becomes more important [3, 20].

To determine $\mathrm{S}(\chi)$, frequency-independent phonon MC simulations are performed, in which all phonons are assigned the same constant MFP. For each simulation, the net heat flow through the heated contact is obtained from the MC calculation and used to determine the corresponding effective thermal conductivity. The suppression factor is then defined as

$$S(\chi) = \frac{k_{eff,gray}(\Lambda, \mathrm{D})}{k_{bulk,gray}(\Lambda)}. \qquad (6)$$

Here, $k_{eff,gray}(\Lambda, \mathrm{D})$ is the effective thermal conductivity obtained from gray-phonon MC simulations, and $k_{bulk,gray}(\Lambda)$ is the corresponding bulk thermal conductivity evaluated using the same gray-phonon properties. The calculation is repeated over the prescribed MFP range while keeping $r_0$ fixed, thereby constructing the suppression function $S(\chi)$ over a range of $\chi = \Lambda/\mathrm{D}$. The MC domain size is maintained at least ten times larger than the phonon MFP to minimize finite-domain effects. Fig. 4 compares the gray-body phonon MC results with four analytical fitting expressions given by Eqs. (7)–(10), along with the approximate solution reported by Shin *et al*. [20]. This solution was obtained using the modified ballistic-diffusive equations (m-BDEs) developed by Kwon *et al*. [46], which build on the ballistic-diffusive approach introduced by Chen [21]. The resulting suppression function deviates from the present gray-body phonon MC results in Fig. 4 due to the differences between the solutions of the m-BDEs and those of the exact phonon BTE.

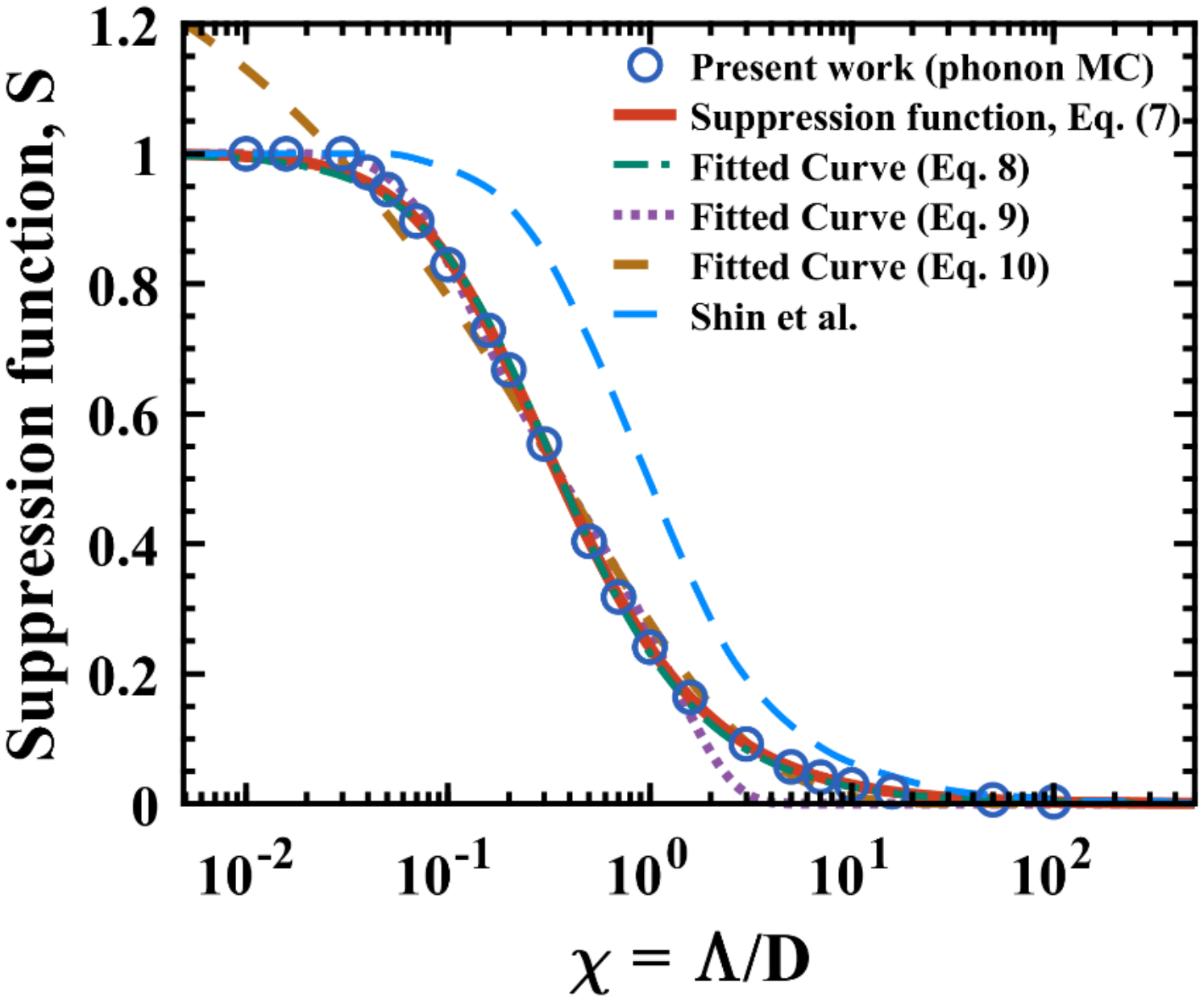

**Fig. 4.** Suppression function $S(\chi)$ as a function of the dimensionless MFP-to-contact-diameter ratio, $\chi = \Lambda/\mathrm{D}$, for an isothermally heated circular contact spot. The gray-body phonon MC results (open circles) are compared with the selected suppression function, Eq. (7) (solid red line), other fitted expressions defined by Eqs. (8)–(10), and the approximate solution reported by Shin *et al.* [20] (blue dashed line).

Four analytical expressions are used to fit the suppression function derived from phonon MC simulations. The first is a rational function proposed in the present work and formulated to recover both the diffusive limit and the ballistic asymptotic behavior:

$$S_1(\chi) = \frac{1 + b\chi}{1 + b\chi + (b/A)\chi^2}. \tag{7}$$

The coefficient $A = 3\pi/32$ is determined by the ballistic limit of heat transport through a circular contact of radius $r_0$. Under the gray-body assumption, the ideal ballistic conductance is given by $G_{\text{ballistic}} = C v_g \pi r_0^2/4$ [47], whereas the corresponding prediction based on Fourier’s law is described by the Maxwell spreading conductance, expressed as $G_{\text{Fourier}} = 4kr_0$ [42]. Here $C$ is the volumetric phonon specific heat, $v_g$ is the phonon group velocity, and $k = C v_g \Lambda/3$ is the lattice thermal conductivity based on the kinetic relationship [1]. Taking the ratio of the two conductances and substituting $\chi = \Lambda/(2r_0)$ gives $G_{\text{ballistic}}/G_{\text{Fourier}} = 3\pi/(32\chi)$. Therefore, the suppression function must approach $3\pi/(32\chi)$ in the ballistic limit $\chi \gg 1$. Eq. (7) is constructed to satisfy this ballistic asymptote and the diffusive limit, $\lim\limits_{\chi \to 0} S_1(\chi) = 1$, with $b$ as the only fitting parameter.

The second expression is a constrained Burr XII function [48]:

$$S_2(\chi) = \left[1 + \left(\frac{\chi}{\chi_c}\right)^p\right]^{-1/p}. \tag{8}$$

The third expression is adapted from the analytical cumulative phonon MFP function proposed by Anufriev *et al.* [49]:

$$S_3(\chi) = 1 + \frac{\chi}{\alpha} W_0 \left[-\frac{\alpha}{2\chi} \exp\left(-\frac{\alpha}{\chi}\right) \operatorname{erfc}\left(\frac{\chi_0 - \chi}{\sqrt{2}\,\beta}\right)\right]. \tag{9}$$

The fourth expression is an empirical complementary-error-function form:

$$S_4(\chi) = \operatorname{erfc}\left[\frac{(\chi/\chi_0)^n - 1}{2}\right]. \tag{10}$$

In Eqs. (7)–(10), $b$, $\chi_c$, $p$, $\alpha$, $\beta$, $\chi_0$, and $n$ are treated as fitting parameters; $W_0$ denotes the principal Lambert-W function. The selected rational model, Eq. (7), satisfies $S_1 \to 1$ as $\chi \to 0$ and $S_1 \sim A/\chi$ as $\chi \rightarrow \infty$. The fitted coefficient is $b = 12.9645$. Eq. (8) also exhibits inverse-$\chi$ behavior in the ballistic limit, but its asymptotic coefficient, $\chi_c$, is determined by fitting rather than by the circular-contact conductance. Unlike Eq. (7), Eq. (9) was not formulated to satisfy the ballistic asymptote for a circular heated contact. Eq. (10) is retained for shape comparison although it does not recover the diffusive limit, *i.e.*, $S_4(0) = \mathrm{erfc}(-0.5) \simeq 1.5205$. Once the suppression function has been determined, the contact-size-dependent effective thermal conductivity is estimated by weighting each contribution to the bulk phonon MFP conductivity distribution by its corresponding suppression factor:

$$k_{\mathrm{eff}}(r_0) = \int_0^{\infty} S\left(\frac{\Lambda}{2r_0}\right) \frac{dk_{\mathrm{accum,bulk}}(\Lambda)}{d\Lambda}\, d\Lambda. \tag{11}$$

Here $k_{\mathrm{accum,bulk}}(\Lambda)$ is the unnormalized cumulative bulk lattice thermal conductivity contributed by phonons with MFPs below $\Lambda$.

### 3.3. Contact-size-dependent effective thermal conductivity in Si and GaN substrates

Fig. 5 compares the effective thermal conductivities of Si and GaN, obtained from frequency-dependent phonon MC simulations, with predictions based on Eqs. (7) and (11). The fitting parameter in Eq. (7) was obtained solely from gray-body phonon MC results. The Si results are also compared with the SThM measurements of Shin *et al.* [20]. For the ten simulated contact radii ranging from 3 to 100 nm, the suppression-function predictions yield mean absolute percentage errors (MAPEs) of 3.25% for Si and 2.70% for GaN when compared with the phonon MC simulation results. The corresponding root-mean-square errors are 0.250 and 0.239 W/(m·K), respectively.

The effective thermal conductivity increases from 1.3 to 26.2 W/(m·K) for Si, and from 0.9 to 23.6 W/(m·K) for GaN as the contact radius increases from 3 to 100 nm. When the phonon MFPs are strongly restricted by $r_0$, the effective thermal conductivity is primarily governed by the product of phonon specific heat $C$ and group velocity $v_g$ [50-52], a regime known as the small-nanostructure-size limit. Although GaN has a higher bulk thermal conductivity than Si, its integrated acoustic-phonon contribution to this product is approximately 25% lower than that of Si. This difference helps explain the lower effective thermal conductivity of GaN at small contact radii, where ballistic phonon transport becomes increasingly dominant.

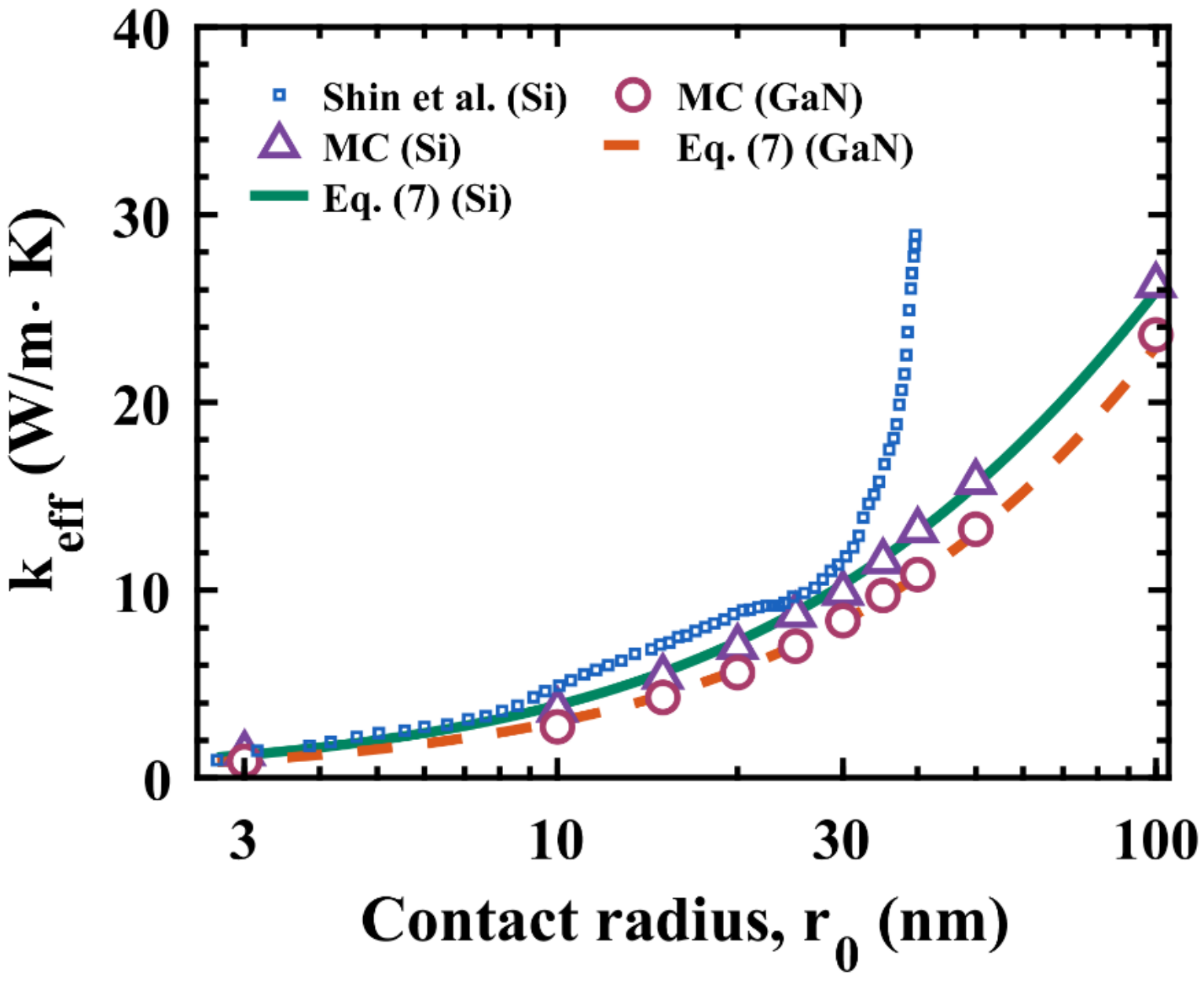

**Fig. 5.** Contact-size-dependent effective thermal conductivity of Si and GaN substrates, obtained from frequency-dependent phonon MC simulations (open triangles for Si and open circles for GaN). The corresponding predictions using the suppression function by Eq. (7) are shown as solid and dashed lines for Si and GaN, respectively. The effective thermal conductivities of a Si substrate, extracted from SThM measurements by Shin *et al*. [20] (open squares), are also included.

Over this comparison range, the effective thermal conductivity of Si decreases strongly with decreasing contact radius. The MC result decreases from approximately 9.9 W/(m·K) at $r_0 = 30$ nm to approximately 1.3 W/(m·K) at $r_0 = 3$ nm, both substantially below the bulk thermal conductivity of 150 W/(m·K). The simulations capture the experimentally observed contact-size dependence, although the deviations generally increase with increasing contact radius. The discrepancies may be attributed in part to uncertainties in the experimental determination of contact radius under varying contact pressures exerted by the AFM tip.

For practical applications, the typical thermal resistance $R_c$ of the AFM cantilever and tip is around $5 \times 10^6$ K/W [53]. At $r_0$=3 nm, the calculated ballistic thermal resistance reaches $6.4 \times 10^7$ K/W and begins to overshadow $R_c$ in the thermal circuit, resulting in significant errors in temperature mapping. Along another line, local thermal conductivity measurements based on SThM may also become invalid for nanoscale tip radii because the data analysis typically assumes diffusive phonon transport [54].

## 4. Conclusions

In this work, phonon MC simulations were used to investigate contact-size-dependent heat spreading beneath idealized nanoscale AFM tip contacts on Si and GaN substrates. The MC domain was coupled to a larger Fourier’s law domain to describe heat spreading over the macroscale substrate, and the effective thermal conductivity was extracted by comparing the MC-predicted heat rate with the corresponding Fourier’s law predictions for the same circular-contact geometry. As the contact radius decreases, long-MFP phonons are increasingly suppressed by ballistic transport beneath the nanoscale contact, leading to a strong reduction in the extracted $k_{\text{eff}}$ for both materials. For Si, the simulated contact-size-dependent $k_{\text{eff}}$ reasonably follows the same qualitative dependence observed in recent SThM measurements, highlighting the importance of ballistic thermal resistance beneath nanoscale AFM contacts as a component of the overall thermal-resistance network. For GaN, the results show that a high bulk thermal conductivity does not directly translate into a high $k_{\mathrm{eff}}$ under nanoscale restrictions for thermal transport. In addition, a geometry-specific suppression function was extracted from gray-body phonon MC simulations and fitted with four analytical expressions. The chosen one-parameter rational function, Eq. (7), satisfies the diffusive limit and the correct ballistic asymptotic behavior. The function is validated against frequency-dependent phonon MC simulations for both materials and can be used to predict the effective thermal conductivity of a semi-infinite substrate with an isothermal circular heating spot on its surface, as encountered in vertical nanostructure–substrate contacts, localized laser heating, and tip–substrate contacts.

## Declaration of competing interest

The authors declare that they have no known competing financial interests or personal relationships that could have appeared to influence the work reported in this paper.

## Acknowledgements

The authors acknowledge financial support from the U.S. Department of Energy (Award No. DE-SC0024340) for the SThM study. This work was also supported in part by the U.S. Department of Energy under Award No. (DE-SC0024201). The authors also acknowledge the computational resources provided by the University of Arizona High Performance Computing (HPC) facility.